\documentclass[manuscript,nonacm]{acmart}

\AtBeginDocument{%
  \providecommand\BibTeX{{%
    \normalfont B\kern-0.5em{\scshape i\kern-0.25em b}\kern-0.8em\TeX}}}

\usepackage{booktabs} 
\usepackage{url}

\usepackage{caption}
\usepackage[all]{nowidow}
\usepackage{wrapfig}

\usepackage{array}
\usepackage{arydshln}
\usepackage{tabularx}
\usepackage{multirow}
\usepackage{arydshln}

\usepackage[utf8]{inputenc}
\usepackage[T1]{fontenc}

\newcolumntype{L}[1]{>{\raggedright\let\newline\\\arraybackslash\hspace{0pt}}m{#1}}
\newcolumntype{C}[1]{>{\centering\let\newline\\\arraybackslash\hspace{0pt}}m{#1}}
\newcolumntype{R}[1]{>{\raggedleft\let\newline\\\arraybackslash\hspace{0pt}}m{#1}}

\usepackage{lipsum,booktabs} 

\def\authnotes{1}
\newcounter{notectr}[section]
\newcommand{\thenote}{\thesubsection.\arabic{notectr}\refstepcounter{notectr}}

\newcommand{\note}[2]{$\ll$#1~\thenote: #2$\gg$}
\newcommand{\cnote}[1]{\ifnum\authnotes=1 \textcolor{blue}{\note{Comment:}{#1}}\fi}

\begin{document}



\title[Deshi Ad Studio]{\textit{`Deshi Ad Studio'}: A Participatory AI Tool for Culturally Grounded Advertisement Making}


\author{ATM Mizanur Rahman}
\affiliation{
  \department{Computer Science}
  \institution{University of Illinois Urbana-Champaign}
  \city{Champaign}
  \state{Illinois}
  \country{USA}}
\email{amr12@illinois.edu}

\author{Arpita Dhar}
\authornote{These authors contributed equally as second authors.}
\affiliation{
  \department{Computer Science and Engineering}
  \institution{Bangladesh University of Engineering and Technology}
  \city{Dhaka}
  \country{Bangladesh}}
\email{arpitadhar436@gmail.com}

\author{Sadia Tasnim}
\authornotemark[1]
\affiliation{
  \department{Computer Science and Engineering}
  \institution{Bangladesh University of Engineering and Technology}
  \city{Dhaka}
  \country{Bangladesh}}
\email{tasnimsadia013@gmail.com}

\author{Farihan Israq}
\authornotemark[1]
\affiliation{
  \department{Computer Science and Engineering}
  \institution{Bangladesh University of Engineering and Technology}
  \city{Dhaka}
  \country{Bangladesh}}
\email{othiya2003@gmail.com}

\author{Sharifa Sultana}
\affiliation{
  \department{Computer Science}
  \institution{University of Illinois Urbana-Champaign}
  \city{Champaign}
  \state{Illinois}
  \country{USA}}
\email{sharifas@illinois.edu}

\renewcommand{\shortauthors}{Rahman et al.}

 \begin{abstract} 
 
 Sellers in informal e-markets increasingly use generative AI to create advertisements for their small businesses at a lower cost and in less time. However, they often struggle to develop meaningful stories, convey believable emotions, and represent local cultural practices. Through interviews with 34 participants in Bangladesh, we found that buyers often interpreted advertisements differently from what sellers intended and identified problems that sellers had overlooked. Drawing on these findings, we designed \textit{Deshi Ad Studio}, a socio-technical system that supports sellers in creating and revising AI-assisted advertisements through feedback from local audiences. Our evaluation with 26 participants revealed several challenges in representing local cultures, balancing sellers' creative decisions with buyers' suggestions, and meeting buyers' expectations for trustworthy advertisements. Based on these findings, we discuss how AI-assisted creative tools can support local audience participation while accounting for sellers' limited resources, their relationships with buyers, and the diversity of cultural experiences in informal e-markets. 
 
 \end{abstract}







\settopmatter{printfolios=true}

\begin{teaserfigure}
\includegraphics[width=\textwidth]{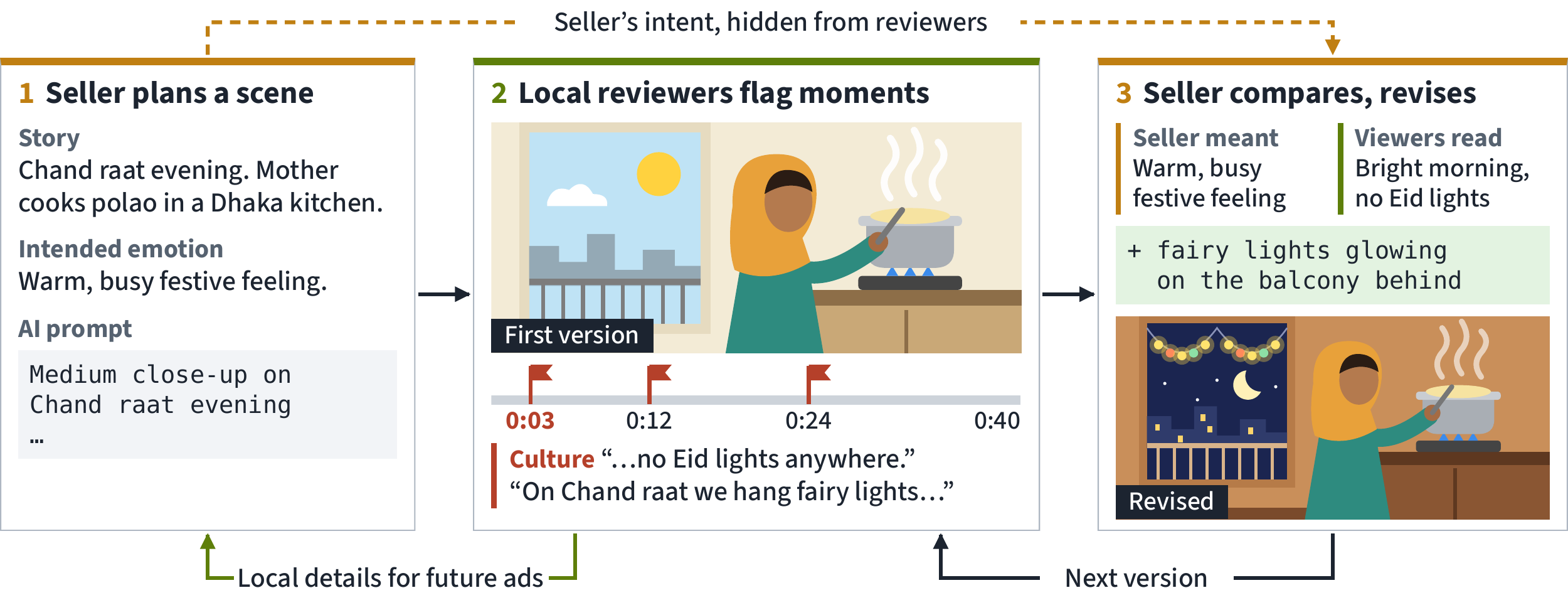}
\caption{\textit{Deshi Ad Studio} brings local audiences into AI-assisted advertisement making. (1) A seller plans a scene and its intended emotion. (2) Local reviewers, who do not see this intent, flag moments that feel wrong and share local knowledge. (3) The seller compares intent with interpretation and decides how to revise. Based on an example project; kitchen scenes are illustrations, not system output.}
\Description{Three connected panels: a seller's scene plan and prompt; a morning kitchen scene with three flags on a timeline and a comment about missing Eid lights; and a comparison of intent and interpretation with a revised evening scene showing fairy lights. Arrows show local details returning to planning and the next version returning to review.}
\label{fig:teaser}
\end{teaserfigure}

\maketitle


\section{Introduction}
Informal e-markets have become an important part of everyday economic life across the world. People use social media and messaging platforms such as Facebook, Instagram, and WhatsApp to promote products and run small businesses~\cite{wyche2013hustling,moser2017communitycommer,chen2022beyondvirtual, rahman2026daiem}. In many parts of the Global South, these platforms allow people to start businesses with limited financial resources~\cite{chandra2017bazaar,bhattacharya2019ict,joshi2025reselling}. In Bangladesh, for example, many small business owners, particularly women, operate their businesses from home through Facebook pages and groups~\cite{mim2022fcommerceand,saha2026deprivedof,rahman2025bangladeshcommerce}. Since buyers cannot examine products before purchasing them, how sellers present their products shapes buyers' trust~\cite{hong2014productfit,aladwan2023solvingthe,rahman2026boniksomiti}. However, creating advertisements, particularly video advertisements, requires considerable time, money, and experience~\cite{liu2023aiempoweredpers,karnatak2025acaifor}. Recent advances in generative AI have made it easier for sellers to create advertisements themselves~\cite{palani2024evolvingroles,moruzzi2026exploringthe,kim2026whenai}. For example, they can use AI tools to develop stories, write scripts, generate images and videos, and edit their content~\cite{wang2024reelframerhuman,wang2024podreelshumanai,huh2025videodiffhumana}.

However, people with limited creative and technical experience often struggle to communicate their ideas to AI tools and revise the generated content~\cite{zamfirescupereira2023whyjohnny,mahdavigoloujeh2024isit,park2024weare}. Studies in South Asia have also shown how generative AI tools reproduce cultural stereotypes and overlook local practices~\cite{qadri2023aisregimes,mim2024inbetweenvisual,zhang2024partialityand}. These challenges are particularly relevant to advertisement making, where familiar stories and experiences help viewers relate to a product~\cite{escalas2004imagineyourself,phillips2010narrativeand,kang2020therole}. For example, a seller's portrayal of a religious festival or a family gathering may appear unfamiliar to buyers who experience these occasions differently.  Previous research has documented cases of buyers being deceived by AI-generated product images in Bangladeshi informal e-markets~\cite{rahman2026boniksomiti}.

Researchers in human--computer interaction (HCI) and related fields have explored how generative AI can support creative work and advertisement production~\cite{davis2024fashioningcreat,wang2024promptcharmtext,karnatak2025acaifor,hegemann2026tomigointerpret}, how consumers perceive and trust AI-generated advertisements~\cite{koning2025disclaimerthis,feng2025decodingthe,washima2026aigeneratedadve,shen2026theai}, and how audience feedback can help creators revise their work~\cite{xu2014voyantgeneratin,kotturi2021theunique,choi2025proxonasupporti}. However, little is known about how informal e-market sellers in Bangladesh create AI-assisted advertisements and how buyers interpret them. While community-centered design efforts in Bangladesh have addressed culturally inappropriate content, misinformation, and trust-related problems~\cite{sultana2025sochetona,rahman2026boniksomiti}, how local audiences could support sellers in creating and refining advertisements remains underexplored. We seek answers to the following research questions:

\begin{itemize}

    \item \textbf{RQ1:} How do sellers in Bangladeshi informal e-markets create advertisements using generative AI, and what challenges do they encounter throughout the advertisement-making process?

    \item \textbf{RQ2:} How do buyers in Bangladeshi informal e-markets perceive and interpret AI-assisted advertisements, and what factors shape their trust in these advertisements?

    \item \textbf{RQ3:} How can we design a socio-technical arrangement that supports sellers in creating and refining AI-assisted advertisements through local audience participation, and what opportunities and tensions emerge from its evaluation?

\end{itemize}

To answer these questions, we conducted a multi-phase study. In the first phase, we conducted semi-structured interviews with 34 participants in Bangladeshi Informal e-market. We found that although generative AI reduced the time and cost of advertisement production, sellers often relied on trial and error due to their limited advertisement-making knowledge. They struggled to develop coherent stories, convey believable emotions, represent local cultural practices, and determine how to revise their advertisements. Buyers sometimes interpreted advertisements differently from what sellers intended and identified problems that sellers overlooked. Sellers expressed interest in receiving such feedback before publication. Buyers' trust depended on the product category, the seller's reputation, and how AI was used, with many preferring to see actual products and real people interacting with them.

Drawing on these findings, we identified four design goals: (G1) supporting coherent and culturally grounded advertisement creation, (G2) incorporating local audience feedback into review and revision, (G3) balancing AI-generated content with human involvement and actual product representations, and (G4) guiding sellers through advertisement-making decisions. With these goals in mind, we designed and prototyped \textit{Deshi Ad Studio}, which allows sellers to develop advertisements, receive feedback on individual scenes from local audiences, and decide how to revise them. In the final phase, sellers used \textit{Deshi Ad Studio} to create advertisements and conducted individual interviews with sellers and buyers to understand their experiences with the system and the challenges they encountered.

Our work makes four contributions to HCI, human--AI interaction, and research on informal e-markets in the Global South. First, we provide an in-depth account of how sellers in Bangladeshi informal e-markets create AI-assisted advertisements, the challenges they encounter, how buyers interpret these advertisements, and what shapes their trust. Second, drawing on our findings, we identify limitations in existing advertisement-making practices and develop four design goals grounded in buyers' and sellers' experiences. Third, we prototype and evaluate \textit{Deshi Ad Studio}, a socio-technical system that brings together sellers, local audiences, and AI to support advertisement creation, review, and revision. Finally, we examine the tensions surrounding cultural representation, audience participation, sellers' creative control, and the unequal costs of establishing trust. We discuss their implications for designing AI-assisted creative tools for informal e-markets.
\section{Related Work}

\subsection{Informal E-Markets and AI-Assisted Advertisement Making}

Prior work in HCI and social computing has shown how people use social media and messaging platforms for everyday economic activities \cite{wyche2013hustling,moser2017communitycommer,chen2022beyondvirtual}. In the Global South, small business owners adapt these platforms to their existing business practices and available resources \cite{chandra2017bazaar,pal2018digital,bhattacharya2019ict}. For example, garment sellers in India use \textit{WhatsApp} to work with local resellers while avoiding the costs and restrictions of formal e-commerce platforms \cite{joshi2025reselling}. However, small business owners also struggle with the increasingly complex and expensive features of \textit{WhatsApp Business} \cite{de2025businesson}. In Bangladesh, many sellers, particularly women, run businesses from home through \textit{Facebook} \cite{mim2022fcommerceand,saha2026deprivedof}, where they promote products, communicate with customers, and arrange transactions \cite{rahman2025bangladeshcommerce,rahman2026boniksomiti}. How people engage with advertisements varies across social media platforms and content types \cite{voorveld2018engagement,shahbaznezhad2021role}. Creators accordingly adapt their content to different platforms and audiences \cite{ma2023multiplatformco}. However, producing promotional videos requires considerable time, money, and experience \cite{liu2023aiempoweredpers}, making it particularly challenging for small business owners with limited resources and design experience \cite{karnatak2025acaifor}.

Generative AI has introduced new ways of creating written, visual, and audiovisual content \cite{palani2024evolvingroles,moruzzi2026exploringthe,kim2026whenai}. Researchers have explored how AI can support storytelling, scriptwriting, storyboarding, and video editing \cite{wang2024reelframerhuman,wang2024podreelshumanai,huh2025videodiffhumana}. For example, Karnatak et al. developed \textit{ACAI}, an AI-assisted advertisement-making tool. Their study with 16 small business owners in London showed how structured guidance on describing their brands, audiences, and advertising goals helped participants communicate their ideas to AI and gain greater control over their advertisements \cite{karnatak2025acaifor}. However, users often struggle to express their ideas and revise their prompts \cite{zamfirescupereira2023whyjohnny,mahdavigoloujeh2024isit,park2024weare}. They often learn through experimentation, online tutorials, and interactions with other users \cite{sanchez2023examiningthe,liu2026howcreatives}. In Bangladesh, researchers found that text-to-image AI tools struggled to understand local expressions and represent familiar art, architecture, and cultural diversity \cite{mim2024inbetweenvisual}.

While prior work has examined AI-assisted creative practices for advertisement making, little is known about how informal e-market sellers in Bangladesh navigate the entire advertisement-making process. In particular, how sellers develop ideas, translate them into stories and scenes, combine different AI tools, and evaluate and revise their advertisements remains underexplored. This gap motivates us to examine how sellers in Bangladeshi informal e-markets create advertisements using generative AI and what challenges they encounter throughout this process (RQ1).

\subsection{Cultural Representation, Audience Interpretation, and Trust in AI-Assisted Advertisements}

In informal e-markets, buyers often rely on photographs, videos, and descriptions shared by sellers to assess products. Since they cannot easily examine products before purchasing them, they often remain uncertain about product quality and seller reliability~\cite{hong2014productfit,aladwan2023solvingthe,herzallah2025mitigatingselle}. Buyers draw on sellers' reputations, product information, and other customers' experiences to address these uncertainties~\cite{luca2017designingonline,kanani2021breakingthe,moser2017communitycommer}. However, the use of generative AI raises further concerns about whether advertisements accurately represent products. For example, Prior study found  how a buyer in Bangladesh received an Islamic calligraphy frame that differed considerably in material and appearance from its advertised image. The seller later acknowledged that the image was AI-generated ~\cite{rahman2026boniksomiti}. Beyond presenting products, advertisements use stories to help viewers imagine themselves using them~\cite{escalas2004imagineyourself,phillips2010narrativeand,kang2020therole}. How a story unfolds, who tells it, and how viewers relate to its characters shape their emotional responses~\cite{kang2020therole,phillips2010narrativeand}. Researchers have also examined how viewers respond to AI-generated characters and product images~\cite{feng2023aiinfluencers,califano2024assessingthe,phan2026signalcompetiti}.


How viewers relate to an advertisement also depends on their familiarity with the people, places, and cultural practices depicted in it. HCI researchers have examined how generative AI represents different cultural and social groups~\cite{qadri2023aisregimes,mim2024inbetweenvisual,mack2024theyonly,zhang2024partialityand,wang2025howdoes,singh2026beyondcategorie}. Qadri et al.~\cite{qadri2023aisregimes} found that AI-generated images of South Asian communities often reflected outsiders' perspectives and reproduced cultural stereotypes. Similarly, Zhang et al.~\cite{zhang2024partialityand} found that AI sometimes combined cultural elements in ways that misrepresented local cultures. Even members of the same community may disagree about how they should be represented~\cite{mack2024theyonly,wang2025howdoes}. Thus, a story that a seller considers culturally familiar may appear unfamiliar to its intended audience. Viewers' trust in advertisements and the organizations behind them may also change when they learn that AI was used~\cite{koning2025disclaimerthis,dineva2026generativeai,chen2026disclosurein,shen2026theai}. Their responses depend on their familiarity with AI, how its use is disclosed, and their prior knowledge of the brand~\cite{feng2025decodingthe,chen2026disclosurein,weiss2026aiadvertisingto,shen2026theai}.


While prior work has examined consumers' responses to AI-generated advertisements, little is known about how buyers in informal e-markets interpret advertisements created by sellers themselves. In particular, how buyers draw on their everyday experiences to interpret stories, emotions, and cultural practices, and how they judge whether an advertisement reflects the product they will receive, remain underexplored. This gap motivates us to examine how buyers in Bangladeshi informal e-markets perceive and interpret AI-assisted advertisements and what factors shape their trust in these advertisements (RQ2).

\subsection{Community-Centered Design and Human--AI Collaboration in Advertisement Making}

HCI researchers have explored how technologies can build on existing social relationships, everyday practices, and local knowledge in the Global South~\cite{sambasivan2010intermediated,rangaswamy2011cutting,rumanyika2022design,rohanifar2022kabootar}. In Bangladesh, several studies have involved community members in addressing problems affecting their everyday lives~\cite{ahmed2014protibadi,sultana2021unmochon,sultana2022shishushurokkha,sultana2025sochetona,rahman2026boniksomiti}. For example, Sultana et al.~\cite{sultana2025sochetona} designed \textit{Socheton}, which brings together community members, healthcare professionals, and AI to address misinformation and culturally inappropriate language in reproductive health education. Similarly, Rahman and Sultana~\cite{rahman2026boniksomiti} designed \textit{Bonik Somiti} to help buyers, sellers, and group administrators report fraud, share evidence, and resolve disputes. Researchers have also explored how generative AI can help creators develop ideas, explore alternatives, and refine their work~\cite{davis2024fashioningcreat,lawton2023whenis,maier2026partneringwith,lee2026frominfinite,zhang2026entangledmediat}. For example, \textit{PromptCharm}~\cite{wang2024promptcharmtext} helps users understand how prompts influence generated images and revise specific parts of them. Other studies emphasize allowing creators to decide how much control to retain at different stages of their work~\cite{issak2026controlis,imteyaz2026codesigningcoll}. Audience feedback can help creators understand how others perceive their work~\cite{kou2017supportingdistr,chung2022artistsupport,kotturi2019whydo,krishnakumaran2021ami}. In their study of 26 small business owners, Kotturi et al.~\cite{kotturi2021theunique} found that participants struggled to balance reaching wider audiences with receiving trustworthy feedback. Researchers have also designed tools to support audience feedback~\cite{xu2014voyantgeneratin,krishnakumaran2019fosteringfeedba,choi2025proxonasupporti}. For example, \textit{Voyant}~\cite{xu2014voyantgeneratin} helps designers understand what viewers notice and how their interpretations align with the designer's goals. More recently, \textit{Proxona}~\cite{choi2025proxonasupporti} used audience comments to create interactive AI personas that creators could consult while developing new content. However, creators may struggle to interpret feedback, resolve conflicting suggestions, and decide what to change~\cite{foong2017noviceand,yen2017enhancingthe,kou2017supportingdistr}. Foong et al.~\cite{foong2017noviceand} found that experienced designers were more likely than novices to question conflicting feedback and seek further information. Other studies have explored how guiding reviewers, organizing feedback, and suggesting alternative designs can support revision~\cite{ngoon2018interactiveguid,lekschas2021askme,chilton2021visifitstructur}. 

Community participation also raises questions about whose opinions receive greater attention, how responsibilities are shared, and how much control creators retain~\cite{holone2013threetensions,petterson2023playing,ko2025domainexperts,haug2023aligningcrowdwo}. Research in Bangladesh shows that participation can reinforce dominant cultural beliefs and raise privacy concerns~\cite{sultana2021unmochon,sultana2025sochetona}. Collaborative creative work also raises concerns about ownership, recognition, and compensation~\cite{huang2024designtensions,kyi2025governanceof,rezwana2023userperspective, rahman2026ghostcrafting, rahman2025digital}. While prior work has explored community participation, AI-assisted creative work, and audience feedback, little is known about how these can come together to support informal e-market sellers in creating advertisements. In particular, how can sellers draw on local audiences' experiences before publication, navigate conflicting suggestions, and decide where to use AI or their own photographs and videos? Also understanding what such participation involves for buyers and how sellers can benefit from their feedback while retaining creative control. This gap motivates us to explore how we can design a socio-technical arrangement that supports sellers in creating and refining AI-assisted advertisements through local audience participation, and what opportunities and tensions emerge from its evaluation (RQ3).
\section{Phase-1: Understanding Advertisement-Making Practices and Challenges}

In the first phase of our study, we conducted interviews with 34 participants, including 13 sellers, 9 buyers, and 12 participants who were both (see Table~\ref{Tab:demo}). This phase of the study was conducted between July and November. All researchers involved in data collection were native Bengali speakers and familiar with Bangladeshi culture and informal e-market practices. This study was approved by the ethics review committee of the authors' institution.

\subsection{Methods}

\begin{wraptable}{R}{0.48\textwidth}
\vspace{-12pt}
\centering
\begin{tabular}{|rl|}
\hline
Total Participants: & 34 (Female: 19, Male: 15)\\
\hdashline
\multicolumn{2}{|c|}{\textbf{Participant Roles}} \\
\hdashline
Buyer (only): & 9 (Female: 6, Male: 3)\\
Seller (only): & 13 (Female: 8, Male: 5)\\
Buyers \& Sellers (both): & 12 (Female: 5, Male: 7)\\
\hdashline
\multicolumn{2}{|c|}{\textbf{Age Range (in Years)}} \\
\hdashline
18--25: & 14 participants\\
26--35: & 15 participants\\
36--45: & 4 participants\\
46+: & 1 participant\\
\hdashline
\multicolumn{2}{|c|}{\textbf{Years in Informal E-Market}} \\
\hdashline
Minimum: & 9 months\\
Maximum: & 6 years\\
Median: & 3 years\\
\hdashline
\multicolumn{2}{|c|}{\textbf{Platform Used by Participants}} \\
\hdashline
\textit{Facebook} only: & 22 participants\\
\textit{Facebook + Instagram}: & 12 participants\\
\hline
\end{tabular}
\caption{Details of the Phase 1 Participants}
\vspace{-32pt}
\label{Tab:demo}
\end{wraptable}

\subsubsection{Interviews}

We conducted 34 semi-structured interviews with participants involved in Bangladeshi informal e-markets. We recruited participants through Facebook groups, direct messages, personal networks, and snowball sampling. All participants had to be at least 18 years old. Sellers had to have experience creating advertisements for their own businesses using generative AI, while buyers had to have purchased products from informal e-markets and seen AI-assisted advertisements. We asked sellers about their businesses, intended customers, and promotional practices before using generative AI. We then asked them to walk us through their advertisement-making process, from developing an idea to publishing the advertisement. We discussed the AI tools they used, how they developed and revised prompts, and which parts of an advertisement they chose to generate using AI. We also explored their difficulties in developing stories, conveying emotions, and representing local cultural and religious practices. Some sellers showed us their advertisements and explained their intended messages. We collected some of these advertisements to examine how buyers interpreted them. We asked buyers how they encountered AI-assisted advertisements on social media, recognized the use of AI, and decided whether to trust the advertised products. We also discussed what attracted or discouraged their interest and how product types and previous experiences with sellers shaped their opinions. We showed buyers a selection of AI-assisted advertisements. We asked what they thought each advertisement communicated and compared their interpretations with the creators' intended messages. We encouraged them to identify specific scenes they liked, disliked, or found difficult to relate to. We conducted the interviews in person or through Zoom, depending on participants' preferences. Each interview lasted 45--60 minutes. Participants received no financial compensation.

\subsubsection{Data Collection and Analysis}

All interviews were conducted in Bengali and audio-recorded with participants' consent. We first transcribed the recordings in Bengali and then translated the transcripts into English for analysis. Our data included participants' experiences of creating and viewing AI-assisted advertisements, their interpretations of these advertisements, and their suggestions for improvement. We conducted an open coding and thematic analysis of the interview transcripts \cite{boyatzis1998transforming, strauss1990basics}. Four authors independently read an initial subset of transcripts to familiarize themselves with the data and developed preliminary codes through open coding. Examples of initial codes included trial-and-error prompting, scene inconsistency, unnatural emotional expressions, cultural misrepresentation, product appearance, and seller reputation. We then discussed our codes, resolved disagreements, and developed a shared codebook to guide the analysis of the remaining transcripts. We compared sellers' and buyers' accounts, paying particular attention to differences between sellers' intended messages and buyers' interpretations of the same advertisements. Through several rounds of discussion, we refined our codes and grouped related codes into four broad themes, which we discuss below.

\subsection{Unpacking AI-Assisted Advertisement Making in Informal E-Markets}

\subsubsection{Existing Advertisement-Making Practices and Knowledge Gaps}

In this subsection, we discuss how informal e-market sellers use generative AI to create advertisements, the difficulties they face due to their limited knowledge of advertisement making, and how they rely on trial and error to address these difficulties.

\textbf{(a) Advertisement-Making Practices Among Informal E-Market Sellers.} All sellers said they regularly created advertisements to promote their products and attract customers through social media. However, hiring professionals to make advertisements was expensive and time-consuming. Eighteen sellers explained that generative AI helped them create advertisements at a lower cost and in less time. For example, P3 explained that her small business of candle selling made little profit, so it was difficult to afford professional help. Tweleve participants said they used different AI tools at different stages of advertisement making. For example, P4 used ChatGPT to develop stories, Gemini to create shots, Suno AI for songs, and ElevenLabs for voiceovers. P4 also relied on AI to decide where to place the product and how to arrange each scene. While Six participants relied on AI for almost the entire advertisement-making process, eleven others combined AI-generated content with their own work. For example, P12 explained that she used AI for as little as 20\% of the work in some advertisements and as much as 90\% in others, depending on the story she wanted to tell. However, even with the availability of these tools, sellers still had to decide what story to tell, how to present their products, and which parts of an advertisement to create using AI.

\textbf{(b) Limited Advertisement-Making Knowledge.} Seven sellers said though they were familiar with their products and customers, they had limited knowledge of advertisement making. They struggled to decide how to introduce their products, develop a story around them, and arrange different scenes in a meaningful order. They were also unsure how to build an emotional connection between their products and potential buyers. As P18 said

\begin{quote}
\textit{``I know my products well, and I know my customers. But when it comes to making an advertisement, I really do not know how start an advertisement or how to end it, how to present my product in a way that appeals to buyers, or how to build a story around it. ''}
\textbf{(P18)}
\end{quote}

Thirteen sellers explained that even when they had a particular scene in mind, they struggled to describe it to AI through prompts. For example, P5 explained that knowing how to frame a shot and which camera angles to use helped him describe what he wanted more precisely and get better results from AI. Although generative AI enabled sellers to create advertisements on their own, their ability to use these tools effectively was limited.

\textbf{(c) Trial-and-Error-Based Advertisement Creation.} Nine sellers said they relied on trial and error to create advertisements using generative AI. They were unsure how to write a prompt for a particular advertisement. After generating an advertisement, they would examine it, identify the parts they liked or disliked, and modify their prompts accordingly. They repeated this process until they were reasonably satisfied with the advertisement. As P21 said

\begin{quote}
\textit{``If you get the prompt right, you can make some really good advertisements. But I do not know where to find good prompts. Sometimes I search on Google to see if I can find one. Other times, I write a prompt myself based on whatever little I know. Then it is just a matter of trial and error. I keep changing the prompt and trying again until I get a reasonably good advertisement.''}
\textbf{(P21)}
\end{quote}

However, sellers explained even when they had a clear idea of how they wanted an advertisement to look, they struggled to communicate that idea through a prompt. As P12 said

\begin{quote}
\textit{``There have been so many times when I have had a clear picture in my head of exactly what I wanted the advertisement to look like, but I just could not get that across through a prompt. Sometimes there is only one part of the advertisement that I did not like, and I want to change just that part. But I could not figure out which part of the prompt I need to change or how to change it to get the result I want.''}
\textbf{(P12)}
\end{quote}

These findings show that although trial and error helped sellers but they were not fully satisfied with it. Furthermore, sellers' limited knowledge of advertisement making made it difficult for them to assess why an advertisement was ineffective and what they could do to improve it.

\subsubsection{Challenges in Creating Coherent and Culturally Grounded Advertisements} 

We found several challenges related to storytelling, emotional expressions, and cultural and religious representation in AI-assisted advertisements. Buyers identified these problems when watching advertisements, while sellers struggled to address them.

\textbf{(a) Maintaining Storytelling and Narrative Continuity.} Sellers' difficulties in developing a story around their products were also evident in buyers' accounts of watching AI-generated advertisements. Fourteen buyers explained that some advertisements immediately highlighted product features without developing a story around them. They also found little connection between the events shown in different scenes and the product being advertised. As P23 explained,

\begin{quote}
\textit{``There is no background story, nothing to give you any context. They just start trying to sell you the product right away. There is no story that gradually builds your curiosity and makes you wonder why you might want to buy the product. I mean, by the time you finish watching an advertisement like that, you do not even feel like buying the product anymore.''}
\textbf{(P23)}
\end{quote}

Apart from the lack of a background story, Six buyers pointed out inconsistencies across scenes that made it difficult to understand how one scene led to the next. As P28 explained,

\begin{quote}
\textit{``You are supposed to be looking at the same character, but the person you see in one scene looks nothing like the person you saw in the previous one. I mean, if you look at each scene separately, you can understand what is going on. But when you watch the whole advertisement, it does not really feel like there is a story to it. It just starts out of nowhere and ends just as suddenly.''}
\textbf{(P28)}
\end{quote}

These findings show that buyers expected both a meaningful story around the product and a clear connection between individual scenes. Even when buyers understood each scene separately, inconsistencies across scenes made it difficult for them to follow the overall story.

\textbf{(b) Conveying Meaningful and Believable Emotions.} Eight buyers explained that AI-generated characters often expressed happiness, sadness, or excitement differently from how people did in everyday life. Some buyers could even tell whether an advertisement was AI-generated simply by looking at the characters' facial expressions. As P19 explained,

\begin{quote}
\textit{``Characters are always smiling, and even when they are supposed to smile, they smile a little too much. When they are sad, they raise their eyebrows in a way that I do not think most of us could even manage. And when they are happy, they show all their teeth and laugh in a way you hardly ever see anyone laugh in real life. You look at the person's face and think, who actually makes a face like that?''}
\textbf{(P19)}
\end{quote}

Five participants also questioned whether characters' emotional reactions made sense within the story. For example, P26 explained that although a character appeared to be crying quite naturally, she could not understand why the character was so upset given what had happened in the previous scenes. Four sellers also noticed such problems in their own advertisements but struggled to explain to AI how they wanted a character to react in a particular scene. These findings show believable emotions required both natural expressions and reactions that made sense within the story.

\textbf{(c) Representing Local Culture and Religious Practices.} Nine sellers struggled to create advertisements that reflected everyday life and cultural practices in Bangladesh. They explained that AI often generated food, clothing, household items, and decorations that differed from what they would normally see in similar situations. In some cases, AI combined cultural practices from different countries when depicting local festivals and celebrations. As P11 explained,

\begin{quote}
\textit{``Once, I asked AI to generate a scene of a family having breakfast together, and it showed them eating avocados and strawberries. Now, if you think of a mother serving breakfast to her family here in Bangladesh, you would probably expect to see rice, paratha, or something else we commonly eat here. Sometimes, even the people in the scene look like they are from another country. So we have to be very specific when we write our prompts. We have to say things like, `Have her wear a traditional Bangladeshi sari,' `Give her a South Asian skin tone,' or `Include things you would normally see in a Bangladeshi home.' We practically have to spell out every little detail to get AI to understand our culture.''}
\textbf{(P11)}
\end{quote}

However, Six buyers explained that even when advertisements included familiar cultural elements, they sometimes seemed out of place. For example, while discussing an advertisement for a bucket, P9 questioned why it showed Indigenous people celebrating with a large bucket and people carrying buckets around a fish market. P9 also found it unusual to see so much hilsa being fried among the crowd at a local fair. Three sellers also struggled to represent the cultural and religious practices of particular communities within Bangladesh. For example, P25, a Hindu seller, shared her experience of creating an advertisement for \textit{sindoor}, a traditional vermilion powder worn by married Hindu women.

\begin{quote}
\textit{``So I wanted to make an advertisement where a woman would be selling sindoor, and that is what I asked the AI to generate. When I got the advertisement back, I saw that the woman selling sindoor was wearing a hijab. It was almost as if the AI had assumed that everyone in Bangladesh was Muslim. Now, if I show a Muslim woman selling sindoor in my advertisement, who is going to buy it from me?''}
\textbf{(P25)}
\end{quote}

These experiences show how AI misrepresented everyday life in Bangladesh and overlooked cultural and religious differences among its communities.

\subsubsection{Gaps Between Creators' Intentions and Viewers' Interpretations}

Our interviews also revealed mismatches between the meanings sellers intended to convey through their advertisements and the meanings buyers drew from them. Local audiences often identified problems in advertisements that sellers had overlooked.

\textbf{(a) Differences Between Intended Messages and Viewers' Interpretations.} During our interviews, we asked sellers how they decided whether to use AI to create an advertisement. Seven sellers explained that their primary concern was whether they could convey the intended message to their customers. For example, P12 said that as long as her customers received the right information about a product, it did not matter whether she filmed the advertisement herself or generated it using AI. However, buyers explained that for products such as food and clothing, they preferred advertisements featuring real people instead of AI-generated characters. 


\begin{quote}
\textit{``For food products, I do not want to see AI-generated pictures of food, rather I would prefer seeing someone actually eating a burger. Even if they just show me the burger and say, `Look, we have made this burger, and here's what it is like to eat it,' at least then I would know what the burger actually looks like.''}
\textbf{(P33)}
\end{quote}

These accounts reveal a mismatch between what sellers intended to communicate and what buyers expected to learn from an advertisement. For sellers, a filmed video and an AI-generated video could convey the same message. For buyers, however, how the video was made mattered because it influenced whether they could rely on the product or not.

\textbf{(b) The Role of Local Audiences in Identifying Advertisement Problems.} All buyers drew on their own experiences and memories to explain why they found certain scenes in advertisements unfamiliar. For example, while discussing an advertisement intended to remind viewers of Eid celebrations in Bangladesh twenty years ago, P1 questioned how a character was dressed on his way to Eid prayers.

\begin{quote}
\textit{``Honestly, watching that advertisement did not remind me of Eid at all, let alone make me feel nostalgic. [...] I remember when we were little, we would put on our panjabis and go for Eid prayers. But here, you have the boy's father wearing sunglasses on his way to the village mosque for Eid prayers. As far as I can remember, you just did not see people doing that back then. I think the seller should have spoken to ten people or so and asked them what Eid was like twenty years ago.''}
\textbf{(P1)}
\end{quote}


Five sellers said they struggled to judge whether their intended audiences would relate to their advertisements. Some learned about buyers' concerns only after publication. For example, P34 initially expected AI-generated advertisements to attract more customers. However, after speaking with customers, she learned that these advertisements had made some of them doubt the products. She eventually stopped making AI-generated advertisements for homemade cakes and returned to regular promotional posts. Sixteen sellers expressed an interest in receiving feedback from their intended audiences before publishing their advertisements. As P30 explained,

\begin{quote}
\textit{``There have been quite a few times when we have made an advertisement with a particular group of people or a particular community in mind, and they are the very people who ended up not liking it. [...] After all, there is only so much I know about them. [...] Ideally, once I have made an advertisement, I would love to get feedback from eight or ten people from that community.''}
\textbf{(P30)}
\end{quote}

Local audiences could help sellers identify details they had overlooked and explain why particular scenes seemed unfamiliar. Receiving such feedback before publication could help sellers understand how buyers' interpretations differed from their intentions and decide how to revise their advertisements.

\subsubsection{Negotiating Trust and the Role of AI in Advertisement Production}

Buyers' trust in AI-generated advertisements varied depending on how the product was presented, the type of product, and their familiarity with the seller. Buyers also discussed where they found AI useful and where they preferred human involvement.

\textbf{(a) Artificiality and the Importance of Human Presence.} Six buyers explained that they often recognized AI-generated advertisements through characters' extra fingers, unnatural movements, robotic voices, and lip movements that did not match their speech. Even when characters appeared realistic, the lack of movement and familiar sounds in the background made the scenes feel artificial. The involvement of real people also influenced how they perceived the seller. As P1 explained,

\begin{quote}
\textit{``These days, I see even some of the really well-known pages using AI to make their advertisements, so it is becoming quite normal. But when it comes to trust, if I see someone still making advertisements with real people, somewhere in the back of my mind, I feel like they are putting more effort into it. It makes me think that maybe they are a little more sincere about what they do.''}
\textbf{(P1)}
\end{quote}

Five buyers also preferred to see real people using products they would consume or apply to their bodies. For example, P31 explained that seeing an AI-generated character eating food, taking medicine, or applying makeup made her less confident about purchasing those products. These findings show that human presence helped some buyers judge sellers' sincerity and gave others greater confidence in the products being advertised.

\textbf{(b) Product Category and Seller Reputation Shape Consumer Trust.} Eight sellers explained that AI sometimes changed the shape of a product or the writing on its packaging. For example, P8 worried that customers might expect to receive exactly what they saw in the AI-generated advertisement. If the actual product looked different, customers might lose trust in the brand. While sellers worried that AI-generated advertisements could damage their reputation, buyers explained that a seller's existing reputation also influenced their trust in these advertisements. Tweleve buyers considered the number of followers on a seller's Facebook page an indication of how established the business was. As P26 explained,

\begin{quote}
\textit{``If it is already a popular page with, say, a hundred or two hundred thousand followers, I can fully trust them even if they use AI to make advertisements. But if it is a new page or one that has not really established itself yet, and I see that they have made the video using AI, I find it much harder to trust them.''}
\textbf{(P26)}
\end{quote}

Ten buyers explained that their trust in advertisements also depended on the type of product they were purchasing. For example, P16 was reluctant to trust advertisements that appeared poorly made or artificial when purchasing health products or expensive jewelry. However, P16 felt that a poorly made advertisement for a bucket from a well-known brand will have little effect on sales. When buyers knew little about a seller or a product, they relied more heavily on the advertisement to decide whether to make a purchase.

\textbf{(c) Redefining Where AI Should and Should Not Be Used.} Buyers had different opinions about how sellers should use AI in advertisements. Six buyers wanted sellers to disclose their use of AI. As P13 explained,

\begin{quote}
\textit{``I think they should tell us when they have used AI. Most of the time, I can tell just by looking at it, although someone from an older generation might not be able to. [...] There is something different about human creativity and the effort someone puts into making something. [...] So, if they tell us that something was made using AI, at least we can tell the two apart.''}
\textbf{(P13)}
\end{quote}

Five buyers had little objection to sellers using AI to make advertisements more appealing. For example, P10 explained that sellers could use AI to improve an advertisement as long as buyers could still see what the actual product looked like. Three buyers also suggested combining AI-generated content with actual footage of people using the products. 

\begin{quote}
\textit{``If you are going to use AI, you could still have real people in the advertisement and film the actual product where it matters. You could use AI for the background or to add some visual effects. You do not necessarily have to use AI to create the entire advertisement.''}
\textbf{(P33)}
\end{quote}

Buyers' acceptance of AI depended on which parts of an advertisement were AI-generated. Sellers therefore had to consider the product and buyers' familiarity with their business when deciding where to use AI and where to retain actual footage of their products and the people using them.

\subsection{Summary and What Is Missing}

In summary, we found that generative AI reduced the time and cost of advertisement production. However, sellers often relied on trial and error and struggled to develop coherent stories, convey believable emotions, and represent local cultural practices. Even when they identified problems, they were often unsure how to address them. Buyers could identify details that sellers overlooked, but some sellers learned about these concerns only after publication. Furthermore, buyers' trust varied depending on the product, the seller's reputation, and how AI was used. This particularly challenged new sellers who relied on AI to reduce production costs but had yet to earn buyers' trust. Thus, sellers needed support in developing culturally grounded stories, incorporating local audience feedback before publication, and deciding where to use AI and where to retain human involvement. They also needed guidance to understand why certain creative decisions worked or failed and how to improve future advertisements. We translated these needs into four design goals that guided the design of \textit{Deshi Ad Studio}, as detailed in the next section.
\section{Design of Deshi Ad Studio}

Drawing on the findings from our interviews, we designed a socio-technical system, namely \textit{Deshi Ad Studio}, to support sellers in creating and refining AI-assisted advertisements in Bangladeshi informal e-markets. \textit{Deshi} is a Bengali word that refers to something local or belonging to one's own country. We chose this name to reflect the importance of local knowledge, cultural practices, and audience participation in advertisement making. This section describes our design goals and the components and workflow of Deshi Ad Studio.

\begin{figure*}[htbp]
    \centering
    \includegraphics[width=\textwidth]{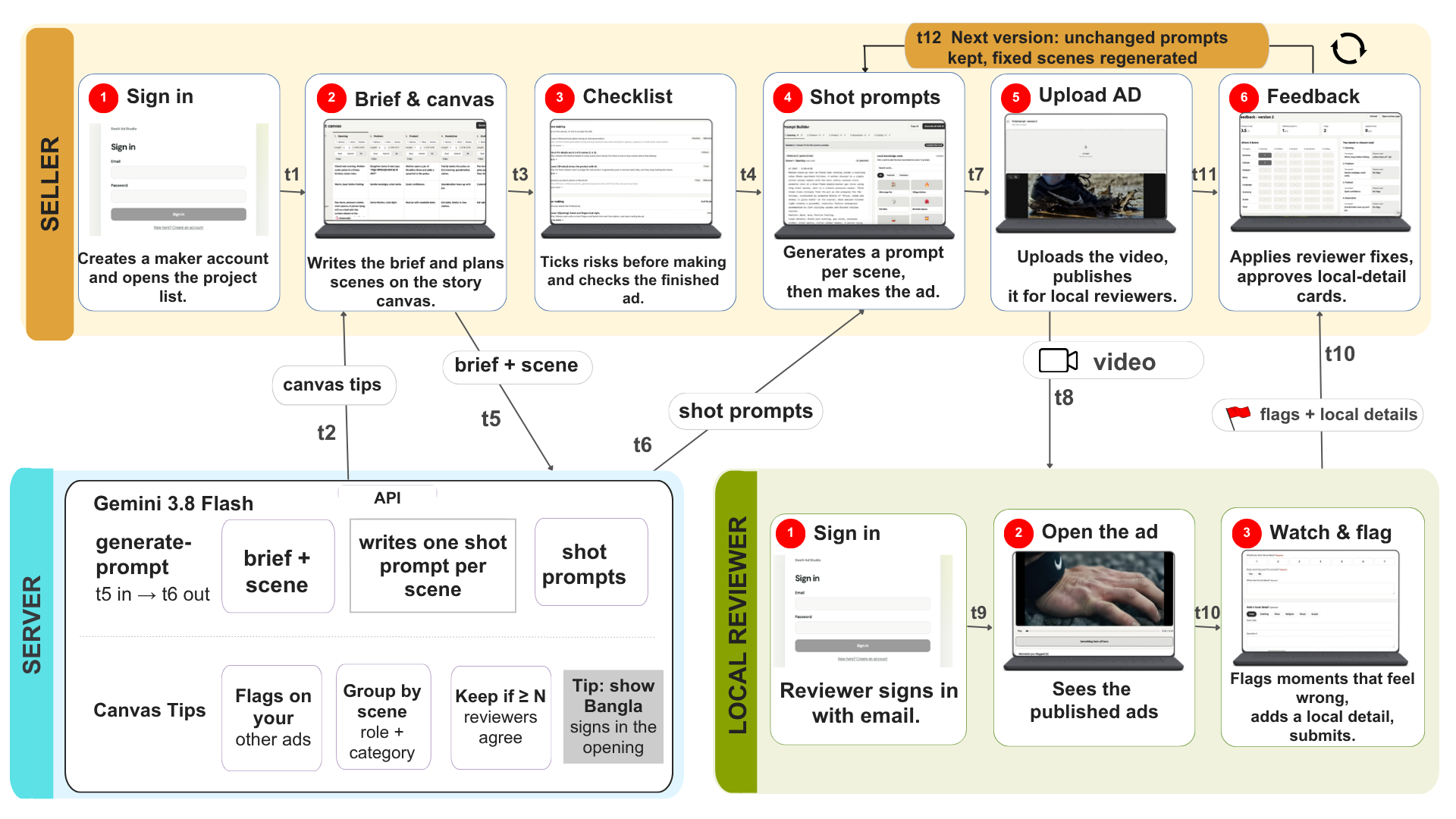}
    \caption{Workflow of Deshi Ad Studio. (1) Seller: after signing in, sellers draft a brief and plan scenes on the story canvas (t1), supported by tips derived from prior reviews (t2). They complete a risk checklist (t3) and proceed to shot-prompt generation (t4). (2) Server: the brief and scene descriptions are submitted to the server (t5), which returns a shot prompt for each scene (t6). Sellers use these prompts to produce an advertisement, then upload and publish it for review (t7). (3) Local Reviewer: the published video becomes available to reviewers (t8), who sign in and open the advertisement (t9), flag problematic moments, and submit local-detail suggestions (t10). Sellers review this feedback (t11) and create the next version by retaining unchanged prompts and regenerating revised scenes (t12). The server also aggregates recurring feedback into canvas tips when a minimum number of reviewers agree, supporting subsequent planning (t2).}
    \label{fig:full_width}
\end{figure*}

\subsection{Design Goals}

Building on our Phase 1 findings, we aimed to design a system that brings together sellers' knowledge of their products, local audiences' experiences, and the content generation capabilities of AI to support advertisement making. We identified four design goals.

\noindent\textbf{G1: Supporting Structured and Culturally Grounded AI Content Generation.}
Sellers struggled to develop coherent stories, convey believable emotions, and represent local cultural and religious practices through AI. Therefore, we aim to help sellers plan their advertisements scene by scene, maintain continuity, incorporate relevant cultural details, and translate their ideas into prompts.

\noindent\textbf{G2: Incorporating Local Audience Perspectives into Advertisement Review and Revision.}
Some sellers learned only after publication that buyers had interpreted their advertisements differently than intended. We therefore aim to enable local audiences to explain how they interpret individual scenes, identify problems, and suggest improvements based on their experiences. Sellers can then decide how to revise their advertisements before publication.

\noindent\textbf{G3: Balancing AI and Human Contributions in Advertisement Production.}
Buyers' trust varied with the product, the seller's reputation, and how AI was used. While buyers welcomed AI-generated backgrounds and visual effects, they often preferred seeing real people using actual products. We therefore aim to help sellers decide which scenes to generate using AI, film themselves, or create by combining both approaches.

\noindent\textbf{G4: Scaffolding Sellers' Advertisement-Making Decisions through Contextual Guidance.}
Sellers often relied on trial and error and struggled to understand why an advertisement was ineffective or how to improve it. We aim to provide explanations relevant to the decisions sellers face and help them learn from audience feedback to improve both current and future advertisements.

\subsection{Components and Workflow of Deshi Ad Studio}

Building on our design goals, we prototyped \textit{Deshi Ad Studio} to support AI-assisted advertisement making through local audience participation. The system has three main components: (A) the Seller Interface, (B) the Local Reviewer Interface, and (C) the Server and AI Services. We describe each component and its workflow below.

\begin{figure*}[htbp]
    \centering
    \includegraphics[width=\textwidth]{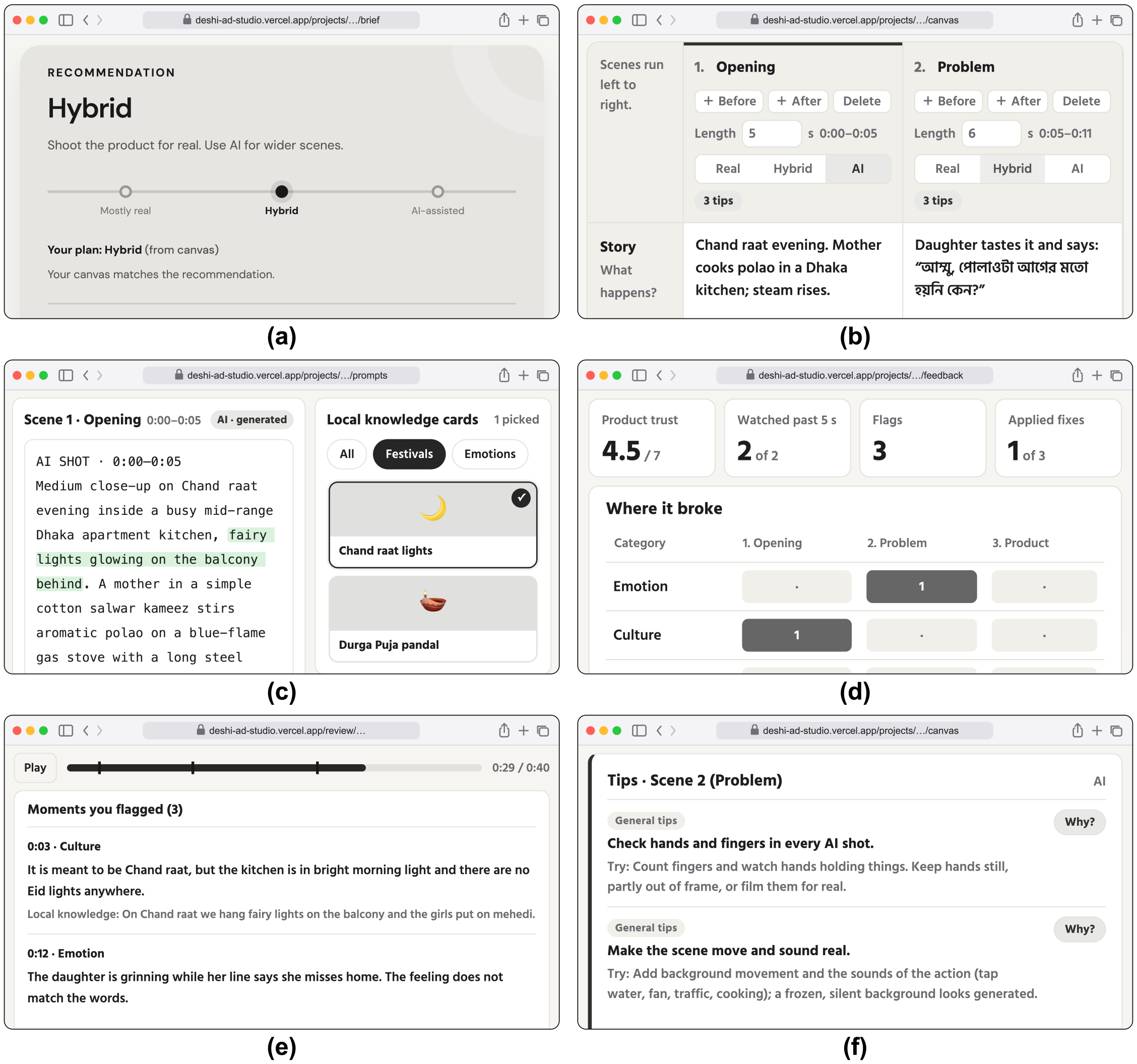}
    \caption{Example interfaces from Deshi Ad Studio. (a)Creators receive a recommendation for real, AI-generated or hybrid production according to product brief. (b) The story-first canvas, where creators organize scenes, specify narrative and emotional intent, and assign scene durations and production models.  (c) The prompt editor, where creators incorporate local knowledge cards into AI-generated scene prompts. (d) The feedback dashboard, which summarizes local reviewer responses, maps flagged issues to scenes, and compares creators' intentions with reviewers' interpretations. (e) The local reviewer interface, where reviewers flag specific moments and describe perceived emotional or cultural mismatches. (f) The canvas recommends tips for the creators from previously generated ads.}
    \label{fig:full_width}
\end{figure*}

\subsubsection{Seller Interface}

Sellers begin by providing the product category, brand reputation, price range, target region, preferred music, budget, main message, and a product photograph. Based on rules derived from our Phase 1 findings, the system recommends real footage, AI-generated content, or a combination of both. For example, it recommends real footage for food, skincare, health products, and expensive items. Each recommendation includes a brief explanation, and sellers make the final decision (G3, G4). Sellers then organize their advertisements scene by scene using the Story-First Canvas. They specify each scene's actions, characters' emotions, cultural details, duration, and production method (G1, G3). They can also add or remove scenes and attach relevant knowledge cards from the Bangladesh Culture Library. The canvas provides contextual tips on storytelling, emotional expressions, and cultural representation based on recurring problems identified by local reviewers in similar scenes, accompanied by a short reviewer quotation. When such feedback is unavailable, it provides general tips based on our Phase 1 findings (G4). Using the brief and canvas, the system generates a three-part checklist that identifies potential problems before production, checks the completed advertisement against production requirements, and tracks reviewers' concerns and corresponding revisions (G4). The Prompt Builder converts scene descriptions and selected cultural knowledge cards into English prompts for AI-generated and hybrid scenes and filming instructions for real scenes (G1). Sellers can copy these prompts into external AI tools. The system also incorporates relevant corrections from previous reviews and alerts sellers when changes to the canvas or cultural references make existing prompts outdated. Once production is complete, sellers upload their advertisements and describe what they intended to communicate through each scene. These descriptions remain hidden from reviewers. Sellers then share their advertisements with local reviewers (G2). The Feedback page displays viewers' trust ratings, willingness to continue watching, comments, and scene-specific flags. Sellers can compare viewers' interpretations with their original intentions and decide whether to revise a prompt, edit the video, or reshoot a scene. They can also approve reviewers' contributions to the Bangladesh Culture Library and upload revised advertisements for another round of review (G2, G4).

\subsubsection{Local Reviewer Interface}

Local reviewers rate their trust in an advertisement on a seven-point scale and indicate whether they would continue watching it. They can pause the video, flag specific moments, select a problem category, explain their concerns, and suggest improvements (G2). Reviewers can also contribute local knowledge by providing a short title, a description of a cultural practice or object, and a supporting photograph. These contributions can inform future advertisements through the Bangladesh Culture Library (G1, G2).

\subsubsection{Server and AI Services}

The server connects sellers, local reviewers, and commercial AI services. It stores advertisement briefs, scenes, advertisement versions, reviews, flags, and cultural knowledge cards. It also supports two AI services. The first sends scene details from the canvas to Gemini 3.8 Flash to generate scene-specific English prompts (G1). The second groups problems flagged in sellers' previous advertisements by scene and problem type to generate contextual design tips (G4).

\section{Users' Feedback on Deshi Ad Studio}

In this phase of our study, we sought to understand how \textit{Deshi Ad Studio} could support sellers in creating and refining AI-assisted advertisements through local audience participation. We were particularly interested in how sellers incorporated buyers' perspectives into their creative decisions and what opportunities and tensions emerged through this process (RQ3). We recruited 26 participants, including 10 sellers, 7 buyers, and 9 participants who were both (see Table~\ref{Tab:userstudy}). Of these participants, 12 had also participated in Phase 1, including 5 sellers, 3 buyers, and 4 who were both. We prepared a user-study package consisting of our prototype, a short user guide in Bengali, and a video demonstrating how the different components of the system supported our four design goals. We shared these materials with participants and invited them to use the prototype. To protect sellers' business interests, we shared the advertisements privately among study participants without requiring sellers to publish them on their business pages.

\subsection{Methods Used to Collect User Feedback}

\subsubsection{Advertisement Creation and Revision by Sellers}

We recruited 19 informal e-market sellers in Bangladesh, of whom 9 had participated in Phase 1. We recruited the remaining participants through Facebook groups, direct messages, personal networks, and snowball sampling. All sellers were at least 18 years old and had prior experience creating advertisements using generative AI. We sought sellers with different levels of advertisement-making experience, production resources, and familiarity with AI tools. We also considered the types of products they sold and the communities they served. After obtaining informed consent, we introduced sellers to the prototype and asked each of them to select a product from their business to advertise. Sellers prepared their advertisement briefs, developed their stories scene by scene, and explored the Bangladesh Culture Library. They could follow or modify the system's recommendations and decide which scenes to generate using AI and which to film themselves. They used their preferred AI and video editing tools to produce the advertisements. We provided technical assistance when necessary while leaving creative decisions to the sellers. Before sharing their advertisements with local buyers, we asked sellers to describe their intended messages and what they wanted to convey through individual scenes. Following the audience review, sellers examined the feedback and decided which suggestions to accept, modify, or reject. They could also retain their original scenes if they considered the suggested changes unnecessary or difficult to implement. We collected the original advertisements and any revised versions for analysis.

\begin{wraptable}{R}{0.48\textwidth}
\vspace{-12pt}
\centering
\begin{tabular}{|rl|}
\hline
Total Participants: & 26 (Female: 15, Male: 11)\\
Also in Phase 1: & 12 participants\\
\hdashline
\multicolumn{2}{|c|}{\textbf{Participant Roles}} \\
\hdashline
Buyer (only): & 7 (Female: 5, Male: 2)\\
Seller (only): & 10 (Female: 5, Male: 5)\\
Buyers \& Sellers (both): & 9 (Female: 5, Male: 4)\\
\hdashline
\multicolumn{2}{|c|}{\textbf{Age Range (in Years)}} \\
\hdashline
18--25: & 12 participants\\
26--35: & 11 participants\\
36--45: & 3 participants\\
\hdashline
\multicolumn{2}{|c|}{\textbf{Years in Informal E-Market}} \\
\hdashline
Minimum: & 9 months\\
Maximum: & 5 years\\
Median: & 3 years\\
\hdashline
\multicolumn{2}{|c|}{\textbf{Platform Used by Participants}} \\
\hdashline
\textit{Facebook} only: & 14 participants\\
\textit{Facebook + Instagram}: & 11 participants\\
Both + \textit{WhatsApp}: & 1 participant\\
\hline
\end{tabular}
\caption{Details of the User Study Participants}
\vspace{-22pt}
\label{Tab:userstudy}
\end{wraptable}

\subsubsection{Advertisement Review by Local Buyers}

We recruited 16 buyers through participating sellers' customer networks, Facebook groups, and personal networks. All buyers were at least 18 years old and had experience purchasing products from Bangladeshi informal e-markets. We included both existing customers and buyers unfamiliar with the participating sellers. We assigned 4 reviewers to each advertisement based on their familiarity with the product, intended community, and cultural practices depicted in it. We first asked buyers to watch the advertisement without sharing the seller's intended message. We asked what they understood from the advertisement and what they expected to receive if they purchased the product. Buyers then used the reviewer interface to flag particular moments, explain their concerns, and suggest improvements based on their own experiences. They could also contribute local cultural knowledge that might help sellers improve their advertisements. 

\subsubsection{Interviews with Sellers and Buyers}

Following the advertisement creation, review, and revision activities, we conducted individual semi-structured interviews. We revisited their advertisements and the feedback they received. We asked how using \textit{Deshi Ad Studio} differed from their usual advertisement-making practices and how the system influenced their storytelling, cultural representations, and decisions about using AI. We also discussed how they handled conflicting suggestions, whether they could implement the changes they agreed with, and whether audience feedback affected their original intentions. Furthermore, we explored how financial constraints, privacy concerns, and relationships with customers influenced their decisions. During the interviews with buyers, we discussed how they interpreted the advertisements, what they found relatable or inappropriate, and what influenced their trust in the products and sellers. We also explored their views on AI disclosure, their comfort in criticizing advertisements created by familiar and unfamiliar sellers, and their willingness to participate in future reviews. Finally, we asked both groups about the benefits and challenges of such a system, their experiences with the interface, and their suggestions for improvement. All interviews were conducted in Bengali, either in person or through Zoom, depending on participants' preferences. Each interview lasted approximately 30-45 minutes. We audio-recorded the interviews with participants' permission and took detailed notes.

\subsection{Data Collection and Analysis}

All interviews were conducted in Bengali and audio-recorded with participants’ consent. We transcribed the recordings in Bengali and translated them into English, checking the translations against the original recordings whenever necessary. We conducted an inductive thematic analysis using open coding. Two authors independently examined an initial subset of the data to familiarize themselves with participants' experiences and develop preliminary codes. We discussed our codes, resolved differences, and developed a shared codebook to analyze the remaining data. Through several rounds of discussion, we refined our codes and grouped them into broader themes. We also compared advertisements before and after audience review to understand how sellers responded to buyers' suggestions. We examined differences between sellers' intended messages and buyers' interpretations, conflicting opinions among reviewers, and sellers' reasons for accepting or rejecting suggestions. 
\section{Findings from Users' Feedback}

We organize our findings into three categories: (1) design concerns and suggestions, (2) cultural representation, creative agency, and trust in AI-assisted advertisement making, and (3) feedback on the user interface and process. Overall, participants found several parts of \textit{Deshi Ad Studio} useful. Nine sellers said that planning their advertisements scene by scene helped them decide how to begin their stories, when to introduce their products, and how to connect one scene to the next. For example, P40 explained that while creating an advertisement for an Eid clothing collection, she could plan when to introduce the dresses and how to show them as part of the family's preparations for Eid. Six sellers revised their advertisements after the audience review. Five buyers said that being able to flag individual scenes helped them explain exactly what they found unfamiliar and suggest how sellers could improve those scenes. However, participants also raised several concerns, which we discuss below.

\subsection{Design Concerns and Suggestions}

First, seven sellers struggled to maintain consistency across AI-generated scenes. For example, P37 used the prompts provided by our system to create an advertisement showing a mother preparing breakfast for her children. However, the mother’s appearance, her clothes, and the interior of the house changed from one scene to another. P41 suggested allowing sellers to describe characters and their surroundings once and automatically including these descriptions in all relevant prompts. Furthermore, P34 wanted to specify which details to retain when regenerating a scene. Second, nine participants questioned whether reviewers' current location alone could indicate their familiarity with a community or its cultural practices. P44 suggested asking reviewers where they grew up, how long they lived there, and which occasions they were familiar with. Four participants also suggested considering reviewers' experiences of purchasing and using particular products. Three sellers wanted to invite existing customers to review advertisements through links shared on Facebook or in personal messages.

Third, three sellers explained that identifying problems through audience feedback did not always help them decide how to address them. For example, if a reviewer found a kitchen unfamiliar, the seller might be unsure whether to change the utensils or the kitchen's arrangement. Even when reviewers suggested specific changes, sellers struggled to communicate them to AI tools. P39 suggested highlighting the part of the original prompt that needed revision and providing alternative ways to write it. However, P32 explained that changing an AI-generated scene might only require editing a prompt. For a filmed scene, the seller might have to bring the same people back to the location and film it again. Participants therefore suggested that the system consider the time and effort required to make each change before recommending it. In addition, Four sellers struggled to manage feedback from multiple reviewers. P40 suggested grouping similar comments by scene and type of problem while retaining individual explanations when reviewers disagreed. Two sellers also wanted to ask reviewers follow-up questions and compare original and revised scenes. Finally, five participants explained that the guidance they needed depended on their experience and the purpose of the advertisement. For example, P40, a clothing seller, questioned the need to develop a story around a problem and its resolution when simply announcing an Eid discount. Three experienced sellers wanted greater control over camera angles, character movements, dialogue, and scene transitions. P35 suggested separate templates for product demonstrations, promotional offers, and storytelling-based advertisements. Participants also wanted the flexibility to skip unnecessary steps and add components according to their needs.

\subsection{Cultural Representation, Creative Agency, and Trust in AI-Assisted Advertisement Making}

\subsubsection{The Tension Between Cultural Authenticity and Cultural Standardization}

While our design aimed to help sellers create culturally grounded advertisements, six participants questioned how our Bangladesh Culture Library represented people from different regions. They explained that people living in the same region could have very different lifestyles. 

\begin{quote}
\textit{``When I saw the kitchen, the first thing that came to my mind was my grandmother's house. [...] But I grew up in a village in Rajshahi, and if you come to our house now, you will see that we have a refrigerator, a gas stove, and pretty much everything you would expect to see in a kitchen in Dhaka. My mother still has a clay stove outside, though. [...] But why is it that whenever we want to show a village, we always end up showing these same things?''}
\textbf{(P35)}
\end{quote}

Four other participants raised similar concerns about repeatedly associating rural households with particular types of houses, clothing, and cooking arrangements. Although we introduced the Culture Library to address the unfamiliar settings generated by AI, repeatedly suggesting the same references could give sellers a limited understanding of how people lived in those communities. Six participants also explained that familiar cultural elements alone did not make an advertisement relatable. For example, our Culture Library describes an Eid meal consisting of polao, korma, and shemai. However, P45 explained that although these dishes were familiar, seeing an entire family having breakfast together did not reflect her experience of Eid mornings, which involved receiving guests and sharing food with neighbors. Three participants also raised concerns about the limited references for different religious and ethnic communities. 

\begin{quote}
\textit{``I could see what people might eat on Eid, what their houses might look like, and things like that, but I could not find anything about Puja. I wanted to show two sisters getting ready to go to the mandap on Ashtami morning, with one helping the other wear her sari. So I ended up writing all those details myself, just like I usually do when I use ChatGPT. I was wondering, if someone who knows very little about our Puja wanted to make an advertisement for us, where would they get those ideas from?''}
\textbf{(P43)}
\end{quote}

Although we introduced the Culture Library to reduce the effort of explaining local practices to AI, sellers from underrepresented communities might still have to provide these details themselves. Repeatedly representing a community through a few familiar examples may overlook differences within that community. At the same time, uneven coverage of cultural practices may leave some sellers with less support than others.

\subsubsection{Negotiating Creative Control and Power in Local Audience Participation}

Five sellers struggled to decide whose suggestions to follow when reviewers disagreed. For example, P38 received conflicting suggestions about when to introduce a sari in an Eid advertisement featuring a daughter surprising her mother with a gift.

\begin{quote}
\textit{``Now, three of the people who watched the advertisement told me that I was taking too long to show the sari. [...] But another person told me that she actually liked the beginning because it reminded her of how she used to save money to buy something for her mother. [...] I ended up cutting quite a bit from the beginning since most of them wanted me to. When I watched it again, I felt like something was missing.''}
\textbf{(P38)}
\end{quote}

Interestingly, the reviewer whose suggestion P38 disregarded was the one who understood the story as he had intended. Six participants also questioned whether our feature for flagging culturally or religiously inappropriate content could help sellers distinguish cultural misrepresentation from reviewers' personal beliefs about how others should dress, speak, or behave. As P15 said

\begin{quote}
\textit{``There was a part in the advertisement where I was standing in front of the camera, showing how to wear the kurta. Someone flagged that part [...] When I read the comment, I saw that the person wanted me to wear an orna [scarf] while showing the dresses. [...] But then I started thinking, if this person is saying it here, how many others might say the same thing in the comments once I post it on my page?''}
\textbf{(P15)}
\end{quote}

Although P15 disagreed with the suggestion, she considered filming the scene again with an orna. Similarly, four other sellers worried that ignoring suggestions from regular customers could affect their relationships with them.  In addition, eight sellers questioned whom they could approach for honest feedback. They felt comfortable sharing unfinished advertisements with friends, relatives, and regular customers but doubted whether they would openly criticize their work. Sharing advertisements with unfamiliar buyers, however, could expose their ideas to potential competitors. Thus, the people who could offer more independent opinions might also be those with whom sellers were most reluctant to share their unfinished work. These concerns show how sellers' social and business relationships could influence whom they approached for feedback, whose suggestions they followed, and how much creative control they could exercise over their advertisements.

\subsubsection{Balancing Persuasion, Authenticity, and the Unequal Costs of Building Trust}

While our design encouraged sellers to show actual photographs and videos of their products, seven buyers questioned how much they could learn about a product from its appearance alone. As P43 said

\begin{quote}
\textit{``I have these dark spots on my face, and what I really want to know is whether using that serum will help me get rid of them. Now, they showed this girl applying the serum, and towards the end of the advertisement, you could hardly see any spots on her face. When you told me that the girl herself was made using AI, I was wondering, whose results were they showing me then?''}
\textbf{(P43)}
\end{quote}

Four buyers also questioned whether simply disclosing the use of AI was sufficient. As P43 pointed out, an advertisement with an AI-generated background and one featuring an AI-generated customer describing their experience could carry the same disclosure. Buyers therefore wanted to know which parts were AI-generated, particularly those showing product demonstrations and customers' experiences. However, five sellers raised concerns about the costs of meeting buyers' expectations. As P21 said

\begin{quote}
\textit{``When I first started, I asked a girl who does modeling for a few clothing pages how much she would charge to make a video wearing three of my dresses. Honestly, I would have to sell quite a few dresses just to make enough profit to pay her. That is how I ended up learning to make these videos with AI. [...] I am the one who needs to convince people to buy and I am also the one who can not afford to do all these things.''}
\textbf{(P21)}
\end{quote}

Furthermore, four sellers operating from home raised privacy concerns. P46 explained that filming how she prepared their pastries could reveal parts of their home she preferred to keep private. Similarly, P3 felt comfortable showing her products to people on Facebook but was reluctant to appear in advertisements or involve family members. AI-generated characters and surroundings helped sellers protect their privacy while promoting their products. For some sellers, the costs of establishing trust also extended beyond money to their personal and family privacy.

\subsection{Feedback on User Interface and Process}

First, six sellers struggled to keep track of their prompts while switching between applications to generate videos and revise prompts. Three participants also wanted the system to automatically save their work and reopen the last scene they had worked on. Two participants requested an upload progress bar and estimated waiting time. Second, reviewers struggled to flag specific moments because they sometimes noticed problems only after watching subsequent scenes. P41 suggested allowing reviewers to replay individual scenes and adjust comment timestamps before submission. Reviewers also wanted to select multiple feedback categories for the same scene, as a character's reaction could be both emotionally exaggerated and culturally inappropriate. Reviewers preferred recording voice messages in Bengali because they found it easier to explain familiar ways of speaking and expressing emotions verbally than in writing. Finally, four sellers wanted reviewers to highlight moments they liked and explain why. P18 explained that removing a scene based on one reviewer's suggestion could unintentionally remove something other viewers enjoyed. Such feedback could help sellers decide what to retain when revising their advertisements.
\section{Discussion}

Previous research has explored how generative AI helps people with limited design experience express their creative ideas~\cite{karnatak2025acaifor,davis2024fashioningcreat,liu2026howcreatives} and how audience feedback helps creators understand others' interpretations of their work~\cite{xu2014voyantgeneratin,kotturi2021theunique,choi2025proxonasupporti}. Our work extends this research to informal e-markets, where the people providing feedback may also be customers whose purchasing decisions influence sellers' livelihoods. Our findings raise questions about whose cultural experiences are represented, whose opinions influence creative decisions, who bears the costs of establishing trust, and what buyers can learn about a product from an advertisement. We discuss the design and broader implications of findings below.

\subsection{Design Implications}

First, our findings showed that sellers struggled to maintain consistency across scenes, while buyers sometimes found it difficult to understand why characters reacted in particular ways (see Sections 3.2.2 and 6.1). Future systems could allow sellers to specify which scenes should share the same characters, products, and surroundings. However, our evaluation also revealed that the guidance sellers needed depended on their experience and the purpose of the advertisement. For example, announcing a promotional offer may not require developing a story. Building on research on creative guidance and control in human--AI collaboration~\cite{liu2026howcreatives,issak2026controlis,hegemann2026tomigointerpret}, we suggest providing different starting points for different types of advertisements and allowing sellers to decide how much guidance they need as they gain experience.

Second, previous research has documented how text-to-image models misrepresent communities and their everyday lives~\cite{qadri2023aisregimes,zhang2024partialityand,mim2024inbetweenvisual}. Although we introduced the Bangladesh Culture Library to address this problem, our evaluation revealed that repeatedly suggesting the same cultural references could overlook differences within a community (see Section 6.2.1). Future systems could offer several examples of the same setting, explain where and when they were collected, and ask sellers about their intended audiences' experiences before recommending cultural details. Drawing on research on community participation in culturally appropriate AI design~\cite{sultana2025sochetona}, we suggest allowing community members to contribute alternative examples, question existing descriptions, and revise them as practices change. Given the limited availability of references for some communities in our prototype, systems should also indicate when information about a community or occasion is limited.

Third, participants questioned whether reviewers' current location alone could indicate their familiarity with particular places, products, or occasions. Sellers also struggled to decide whose suggestions to follow when reviewers disagreed (see Sections 6.1 and 6.2.2). Systems could allow reviewers to describe their relevant experiences and preserve their individual explanations when opinions differ. Building on research on creative feedback and the challenges small businesses face when seeking feedback online~\cite{foong2017noviceand,kotturi2021theunique,haug2023aligningcrowdwo}, we suggest allowing sellers to select reviewers, compare interpretations, and seek clarification. Since sellers also worried about sharing unfinished advertisements with potential competitors, systems could allow them to share selected scenes without revealing offers or other confidential details.

Fourth, our findings showed that identifying problems through audience feedback did not always help sellers decide how to address them. Sellers also explained that the effort required to revise a scene depended on how it was produced (see Sections 6.1 and 6.3). Future systems could help sellers clarify reviewers' concerns and suggest changes accordingly. For AI-generated scenes, systems could suggest which parts of a prompt to revise. For filmed scenes, they could identify what could be edited and what might require filming again. Reviewers could also highlight moments they appreciated and explain why. Comparing original and revised scenes alongside these explanations could help sellers decide what to change and retain. Such support could extend existing work on guided creative feedback and iterative improvement~\cite{ngoon2018interactiveguid,chilton2021visifitstructur,yen2017enhancingthe} by helping sellers understand how individual revisions affect their advertisements.

Finally, we found that showing actual products could still leave buyers uncertain about whether anyone had experienced the results shown in an advertisement. Buyers also questioned whether simply disclosing the use of AI was sufficient (see Section 6.2.3). Building on research on AI disclosure in advertising~\cite{koning2025disclaimerthis,dineva2026generativeai}, systems could record how each scene was produced and help sellers disclose whether AI was used to generate backgrounds, product demonstrations, or results. However, our evaluation also revealed that following our recommendations to include actual footage could create financial and privacy concerns for sellers. Systems could therefore suggest affordable alternatives, such as close-up recordings of products or demonstrations showing only sellers' hands. Such alternatives are particularly important for informal e-market sellers facing financial, social, and privacy constraints~\cite{saha2026deprivedof,rahman2026boniksomiti}.

\subsection{Broader Implications}

Our research raises broader questions about cultural representation in generative AI, the influence of audience participation on sellers' creative decisions, and the unequal responsibilities of establishing trust. We also reconsider what makes an AI-assisted advertisement successful from the perspectives of both sellers and buyers.

\subsubsection{Rethinking Cultural Grounding in Generative AI}

Previous research in HCI and HAI has shown how generative AI systems overlook local knowledge and reproduce cultural stereotypes~\cite{qadri2023aisregimes,mim2024inbetweenvisual,zhang2024partialityand}. Recent NLP research has also questioned the use of national boundaries to understand culture, given the differences among people within the same country~\cite{zhou-etal-2025-culture}. Our Phase 1 findings reflected similar concerns, which motivated us to introduce the Bangladesh Culture Library. However, designing \textit{Deshi Ad Studio} raises an important question about whose experiences do we draw on when deciding what a culturally appropriate advertisement should look like? Replacing avocados and strawberries with rice and paratha in a breakfast scene may make it more familiar to Bangladeshi viewers. Yet, repeatedly associating rural households with clay stoves and tin-roof houses may overlook differences among families in the same village. Thus, efforts to address cultural misrepresentation may themselves reinforce a narrow understanding of a community. This concern is particularly relevant to advertising, where sellers have a commercial interest in choosing cultural details that most buyers will recognize. Over time, these choices could give greater visibility to certain ways of living and celebrating while overlooking others. Furthermore, sellers from underrepresented communities may still have to spend considerable effort explaining their practices to AI.  Consequently, the benefits of cultural grounding may also be unevenly distributed across communities. Building on HCI4D research on community participation in culturally appropriate technology design~\cite{sultana2025sochetona,qadri2023aisregimes}, we argue that greater attention should be given to who contributes cultural knowledge, who decides which representations are appropriate, and who can question and revise them. We also encourage researchers to evaluate how well generative AI accommodates different experiences of the same cultural practice across regions, religions, generations, and socioeconomic backgrounds.

\subsubsection{Negotiating Creative Agency and Power in Community-Participatory AI}

Our research contributes to ongoing discussions in HCI and CSCW on creative agency, audience participation, and human--AI collaboration~\cite{kou2017supportingdistr,lawton2023whenis,issak2026controlis,kyi2025governanceof}. Previous research has shown how audience feedback helps creators understand others' interpretations and improve their work~\cite{xu2014voyantgeneratin,foong2017noviceand,ngoon2018interactiveguid}. However, involving buyers in advertisement making raises additional concerns in informal e-markets, where sellers may depend on the very people reviewing their advertisements for their livelihoods. Kotturi et al.~\cite{kotturi2021theunique} showed how existing relationships, shared experiences, and confidentiality concerns influenced whom small business owners approached for feedback. Our work extends this discussion by examining how these relationships also influence whose suggestions sellers follow. For example, although our design allows sellers to reject suggestions about how they should dress, they may hesitate to disappoint regular customers. Similarly, familiar reviewers may hesitate to criticize sellers' work, while unfamiliar reviewers may be competitors (see Section 6.2.2). Audience participation also raises questions about whose knowledge receives greater recognition when reviewers disagree. For example, following the majority's suggestions could lead sellers to remove a religious practice simply because most reviewers were unfamiliar with it. Previous HCI4D research has highlighted how dominant groups can limit the visibility of marginalized perspectives~\cite{sultana2025sochetona}. AI-generated summaries that prioritize frequently mentioned concerns could further overlook the few reviewers most familiar with a practice. We therefore argue that AI systems supporting collective creative decisions should preserve disagreements and the explanations behind them~\cite{gordon2022jury,sorensen2024position}. AI-generated audience personas could help creators anticipate audience responses~\cite{choi2025proxonasupporti}, particularly when sellers have limited time or access to reviewers. However, we involved local audiences precisely because generative AI often misunderstood their cultural experiences. Asking AI to evaluate its own representations on their behalf could reproduce these misunderstandings, as LLMs can overlook differences among people sharing similar social identities~\cite{wang2024large}. We argue that designing for community participation in AI-assisted creative work requires examining how influence is distributed among creators, audiences, and AI systems. Future research should investigate who participates, whose explanations shape creative decisions, and how freely creators can disagree with their audiences without risking the relationships on which their livelihoods depend.

\subsubsection{The Unequal Costs of Establishing Trust in Informal E-Markets}

Our research joins ongoing discussions in HCI on how digital technologies support small businesses and create economic opportunities for people with limited resources~\cite{rahman2026boniksomiti,saha2026deprivedof,karnatak2025acaifor}. In Phase 1, sellers explained how generative AI allowed them to create advertisements they could otherwise hardly afford (see Section 3.2.1). However, the very circumstances that encouraged sellers to use AI could also make it difficult for them to earn buyers' trust. Signaling theory helps explain how people use observable information to judge qualities they cannot directly observe~\cite{spence1973job,donath2007signals}. For example, P1 associated the effort sellers put into filming advertisements with real people with their sincerity (see Section 3.2.4). When buyers know little about a seller, the effort involved in making an advertisement may itself serve as a signal of credibility. As AI makes visually appealing advertisements easier to produce, buyers may increasingly look for other signs of effort, such as seeing someone prepare or demonstrate the actual product. Our findings also showed that buyers were more comfortable with AI-generated advertisements from established sellers than from unfamiliar ones. Our design therefore encouraged less established sellers to include more actual photographs and footage of their products. Yet, these sellers may have limited access to filming equipment, suitable locations, and people willing to demonstrate their products. Previous research in Bangladesh has documented how women entrepreneurs navigate concerns about privacy, personal safety, and family support while conducting businesses online~\cite{saha2026deprivedof,rahman2026boniksomiti}. For home-based sellers, filming product demonstrations may require revealing parts of their homes or appearing publicly themselves. Using AI-generated characters and surroundings could help them avoid such exposure while promoting their products. Building on HCI4D research on distributive justice and shared community responsibilities~\cite{sultana2022shishushurokkha,sultana2025sochetona}, we argue that placing the responsibility of establishing trust entirely on individual sellers may further disadvantage those with limited resources. E-market platforms, AI service providers, and local business communities could share this responsibility by supporting affordable product demonstrations, maintaining reliable transaction records, and helping buyers learn from other customers' experiences. We invite HCI researchers to examine the accessibility of generative AI in informal commerce by considering both the costs of creating an advertisement and the costs of convincing others to believe what it shows.

\subsubsection{Rethinking Authenticity and the Evaluation of AI-Assisted Advertisements}

Our research contributes to ongoing discussions on the effectiveness of AI-generated advertisements and buyers' trust in AI-generated content~\cite{koning2025disclaimerthis,phan2026signalcompetiti,washima2026aigeneratedadve}. Previous research has examined how visual appeal, storytelling, and emotional engagement influence buyers' interest and willingness to purchase products~\cite{escalas2004imagineyourself,kang2020therole,califano2024assessingthe}. In Phase 1, buyers explained that unnatural facial expressions and movements made advertisements less appealing. However, these details also helped them recognize AI-generated advertisements (see Sections 3.2.2 and 3.2.4). We designed \textit{Deshi Ad Studio} to help sellers make characters behave more naturally and tell stories that local audiences could relate to. However, these improvements may also make it harder for buyers to tell whether the experiences shown in an advertisement were real or AI-generated. Previous research in Bangladesh has documented cases where buyers received products that differed from their AI-generated representations~\cite{rahman2026boniksomiti}. Our work extends this discussion by questioning what buyers can learn even when the product itself is accurately represented. We therefore argue that authenticity in advertising extends beyond the product itself to how it is demonstrated, the experiences attributed to its users, and the outcomes associated with its use. These distinctions also have implications for research on AI disclosure in advertising~\cite{koning2025disclaimerthis,dineva2026generativeai,chen2026disclosurein}. Two advertisements may carry the same AI-generated content label even though one uses AI to change a background and the other to generate a customer's account of using a product. The usefulness of disclosure therefore depends on whether it helps buyers understand which experiences and claims they have reason to believe. We argue that evaluating AI-assisted advertisements should also involve examining the expectations they create. An advertisement may persuade buyers to purchase a product while creating expectations the seller cannot fulfill. Alongside visual quality, coherence, and persuasiveness, researchers could examine what buyers expect to receive, how they expect the product to work, and how closely these expectations match their experiences after using it. This would help HCI and AI researchers understand whether improvements in advertisement-making technologies also help buyers make informed purchasing decisions.
\section{Limitations and Future Work}

Our work has several limitations. First, we recruited participants through Facebook groups, personal networks, direct messages, and snowball sampling. Thus, our findings may not represent the experiences of all informal e-market sellers and buyers across Bangladesh. Second, we focused on sellers who used generative AI to create advertisements for their own businesses. However, some sellers also rely on independent video editors and advertisement makers to promote their products. Our study did not examine how these individuals collaborate with sellers or incorporate buyers' feedback into their work. Third, we evaluated \textit{Deshi Ad Studio} through a prototype-based user study where advertisements were shared privately among participants. While this allowed us to understand how sellers created and revised advertisements and how buyers interpreted them, we could not examine how sellers would use the system in their everyday business practices over time. In future work, we plan to conduct a longer-term field study with sellers and buyers from different regions and communities across Bangladesh. We also plan to include independent video editors and advertisement makers to understand how they collaborate with sellers, make creative decisions, and incorporate buyers' feedback into their advertisements. Finally, we plan to examine how sellers use \textit{Deshi Ad Studio} in their everyday business practices, how they revise advertisements based on audience feedback, and how buyers respond to these advertisements after publication.

\section{Conclusion}

In this paper, we investigated how informal e-market sellers in Bangladesh use generative AI to create advertisements, how buyers interpret these advertisements, and what shapes their trust in them. Through interviews with 34 participants, we found that although generative AI helped sellers reduce the time and cost of advertisement production, they struggled to develop coherent stories, convey believable emotions, and represent local cultural practices. Drawing on these findings, we developed four design goals and prototyped \textit{Deshi Ad Studio}, a socio-technical system that supports sellers in creating and revising AI-assisted advertisements through local audience participation. Our evaluation with 26 participants revealed challenges surrounding whose cultural experiences are represented, whose suggestions sellers follow, and how freely sellers can make creative decisions when their reviewers are also their customers. We also found that meeting buyers' expectations for trustworthy advertisements could impose financial and privacy costs on the very sellers who turned to AI to overcome such constraints. Our work contributes to HCI and human--AI interaction by highlighting the importance of considering sellers' everyday business constraints, their relationships with buyers, and the diversity of local experiences when designing AI-assisted creative tools for informal e-markets.



\bibliographystyle{ACM-Reference-Format}
\bibliography{sample-base}

\end{document}